\documentclass[conference]{IEEEtran}
\IEEEoverridecommandlockouts
\usepackage{cite}
\usepackage{amsmath,amssymb,amsfonts}
\usepackage{graphicx}
\usepackage{booktabs}
\usepackage{array}
\usepackage{xcolor}
\usepackage{optidef}
\usepackage{algorithm}
\usepackage{hyperref}
\usepackage{algpseudocode}
\usepackage[bottom]{footmisc}
\usepackage{tikz}
\usetikzlibrary{positioning,fit,arrows.meta,calc}

\newcommand{\Ekeep}{E^{\mathrm{keep}}}
\newcommand{\Eres}{E^{\mathrm{res}}}
\newcommand{\Ewait}{E^{\mathrm{wait}}}
\newcommand{\Pkeep}{P_{\mathrm{keep}}}

\begin{document}

\title{Belief-Aware World Models for Proactive Resource Selection in NR-V2X Sidelink Networks}

\author{
    \IEEEauthorblockN{
        Loc~X.~Nguyen\textsuperscript{1}, Ji~Su~Yoon\textsuperscript{1},  Mrityunjoy~Gain\textsuperscript{1}, Avi~Deb~Raha\textsuperscript{1}, Huy~Q.~Le\textsuperscript{2},\\
        Eui-Nam Huh\textsuperscript{1},
        and Choong Seon Hong\textsuperscript{1}\textsuperscript{*}
    }
    \IEEEauthorblockA{
        \textsuperscript{1}School of Computing, Kyung Hee University, Yongin-si 17104, Republic of Korea\\
        \textsuperscript{2}G-LAMP Nexus Institute, Kyung Hee University, Yongin-si, 17104, Republic of Korea
    }
    \vspace{-11mm}
}

\maketitle

\begin{abstract}
New radio vehicle-to-everything (NR-V2X) Mode~2 enables vehicles to exchange safety messages without base station coordination through sensing-based semi-persistent scheduling (SB-SPS). However, due to half-duplex operation, vehicles that transmit in the same slot cannot detect each other, and their persistent reservations can cause long communication blackouts. To address this problem, we propose a belief-aware world model (BA-WM) for proactive resource selection. Specifically, BA-WM estimates hidden neighbor reservations using an action-dependent observation model and the sidelink received signal strength indicator, and it predicts how these reservations evolve by following the known SB-SPS rules and learning only the uncertain reception and collision probabilities. Based on these predictions, each vehicle compares the costs of keeping its resource, reselecting a new resource, and waiting for further observations. Simulation results show that BA-WM reduces communication blackouts by 47\%-81\% compared with SB-SPS and achieves the lowest burst-weighted cost and the highest packet reception ratio among a wide range of evaluated schemes at various vehicle densities.
\end{abstract}


\section{Introduction}

\IEEEPARstart{V}{ehicle}-to-everything (V2X) communication enables vehicles to exchange safety-critical information to improve road safety and traffic efficiency~\cite{garcia2021tutorial}. Each vehicle periodically broadcasts cooperative awareness messages (CAMs) containing its position, speed, and heading, typically ten times per second. In 3GPP Release~16, NR-V2X supports CAM transmission over the sidelink, where Mode~2 allows vehicles to select radio resources autonomously through sensing-based semi-persistent scheduling (SB-SPS)~\cite{ts38214r16}. Specifically, each vehicle decodes the sidelink control information (SCI) of its neighbors to exclude their reserved resources, randomly selects one of the remaining resources, and keeps it for 5 to 15 periods when the resource reservation interval is 100~ms~\cite{ts38214r16,ts38321}.

Although semi-persistent reservations make resource usage predictable, they also allow failures to persist over multiple periods. Due to half-duplex operation, vehicles that transmit in the same slot cannot decode each other's SCIs~\cite{gonzalez2019analytical,bazzi2020blind}, and vehicles that reselect in the same period may select the same resource~\cite{gonzalez2019analytical,lee2023oneshot}. Such conflicts cannot be detected through sensing and continue until one vehicle reselects, which can interrupt the communication between nearby vehicles for several seconds and create wireless blind spots~\cite{bazzi2020blind}. For safety applications, such long blackouts are more harmful than a small reduction in the packet reception ratio (PRR).

Several approaches have been proposed to shorten persistent collisions, such as limiting resource reuse~\cite{bazzi2020blind}, one-shot transmissions~\cite{lee2023oneshot}, resource re-evaluation~\cite{molinagalan2024reeval}, and collision feedback~\cite{yoon2021feedback}. However, their effectiveness depends on collision information, which is incomplete under half-duplex operation or requires additional signaling. Meanwhile, learning-based approaches~\cite{ye2019drl,liang2019marl,11192484,hegde2023marl,aslam2024seac} mainly target transmission success, interference, and resource utilization rather than consecutive packet losses, and they do not consider that a vehicle cannot observe its own transmission slot.

World models predict how the environment evolves under different actions, allowing an agent to evaluate future outcomes before making decisions~\cite{ha2018world,hafner2025dreamerv3}. Recently, Wang \emph{et al.}~\cite{wang2026dmwm} proposed a dual-mind world model for link scheduling in millimeter-wave V2X networks, which achieves better data efficiency than model-free reinforcement learning (RL). However, their framework relies on a roadside unit to schedule links centrally, whereas each vehicle in NR-V2X Mode~2 selects its resources independently. Therefore, a world model for Mode~2 must distinguish hidden neighbors from those colliding in other slots, predict the duration of hidden conflicts, and evaluate the potential benefits of resource reselection in reducing future packet losses.

To answer these questions, we propose \textit{BA-WM}, a belief-aware world model for proactive resource selection in NR-V2X Mode~2. First, BA-WM estimates the hidden reservations of neighbors using an action-dependent observation model and the sidelink received signal strength indicator (S-RSSI). Second, a structured world model predicts the future states of these reservations by combining the known SB-SPS rules with learned collision and reception probabilities. Finally, each vehicle uses these predictions to compare the costs of keeping its resource, reselecting a new resource, and waiting for further observations. To the best of our knowledge, this is the first study to develop a world model for resource selection under partial observability in NR-V2X Mode~2. The main contributions of this paper are summarized as follows:
\begin{itemize}
    \item We investigate persistent communication failures caused by half-duplex operation in NR-V2X Mode~2 and formulate a decentralized resource selection problem that considers packet losses and their consecutive duration.
    \item We propose BA-WM, which estimates hidden neighbor reservations from local observations and predicts their future states, so that each vehicle can determine whether to keep or reselect its resource without additional signaling.
    \item We conduct system-level simulations under different vehicle densities and reservation keep probabilities to evaluate the effectiveness of BA-WM in reducing communication blackouts and improving reception reliability.
\end{itemize}

\section{Related Works}\label{Related}

\subsection{Sidelink Resource Selection in NR-V2X}\label{RelatedA}
Several studies have investigated persistent collisions in SB-SPS. The authors in~\cite{gonzalez2019analytical} developed analytical models for LTE-V2X Mode~4 and identified half-duplex, propagation, sensing, and collision errors as the main causes of packet losses. Bazzi \emph{et al.}~\cite{bazzi2020blind} studied consecutive packet losses caused by hidden terminals and half-duplex operation and proposed limiting resource reuse to shorten them. SAE J3161/1 introduces occasional one-shot transmissions on unreserved resources, which the authors in~\cite{lee2023oneshot} further used to detect persistent conflicts and trigger reselection. Other studies rely on Release~16 re-evaluation and pre-emption~\cite{molinagalan2024reeval}, the exchange of upcoming reservations or collision feedback~\cite{jeon2018lookahead,yoon2021feedback}, and Release~17 inter-UE coordination~\cite{ts38214r17}, while~\cite{rolich2025rethinking,lusvarghi2023comparative} compared semi-persistent and dynamic scheduling. However, these approaches either rely on sensing information that misses the vehicles transmitting in unobserved slots or require additional signaling. Therefore, detecting hidden resource conflicts without additional signaling remains challenging.

\subsection{Learning-Based Resource Allocation and World Models}\label{RelatedB}
Learning-based approaches have been applied to vehicular resource allocation~\cite{11775699,11039171}. The authors in~\cite{ye2019drl} adopted decentralized deep Q-learning to select subbands and transmission power for V2V links, while~\cite{liang2019marl} proposed multi-agent RL for V2V links that share the V2I spectrum. For NR-V2X Mode~2, the actor-critic approaches in~\cite{hegde2023marl,aslam2024seac} achieved 15\% to 20\% higher reception probability than SB-SPS under aperiodic traffic, while~\cite{wang2026marlbench} identified generalization to unseen vehicle topologies as a major challenge. World models, such as PlaNet and Dreamer, learn the environment dynamics and plan or train policies on predicted trajectories~\cite{ha2018world,hafner2019planet,hafner2020dreamer,hafner2025dreamerv3,janner2019mbpo}. In wireless networks, the authors in~\cite{wang2026dmwm,wang2025aoiwm} combined a recurrent state-space model with a logic-integrated network to minimize the age of information in millimeter-wave V2X networks, while~\cite{park2023mbrl,chai2025mobiworld,zhao2025worldmodels} adopted learned environment models for channel access, mobile networks, and edge intelligence, respectively. However, these models rely on centralized information or do not consider the hidden states caused by half-duplex operation. Unlike these works, our proposed framework operates independently at each vehicle and considers the effects of resource selection on both future communication performance and the information available to the vehicle.

\section{System Model and Problem Formulation}\label{System}

In this section, we first describe the network model and the sidelink resource selection procedure in NR-V2X Mode~2. Then, we discuss the sensing limitations caused by half-duplex operation and formulate the resource selection problem.

\begin{figure*}[t]
\centering
\includegraphics[width=\textwidth]{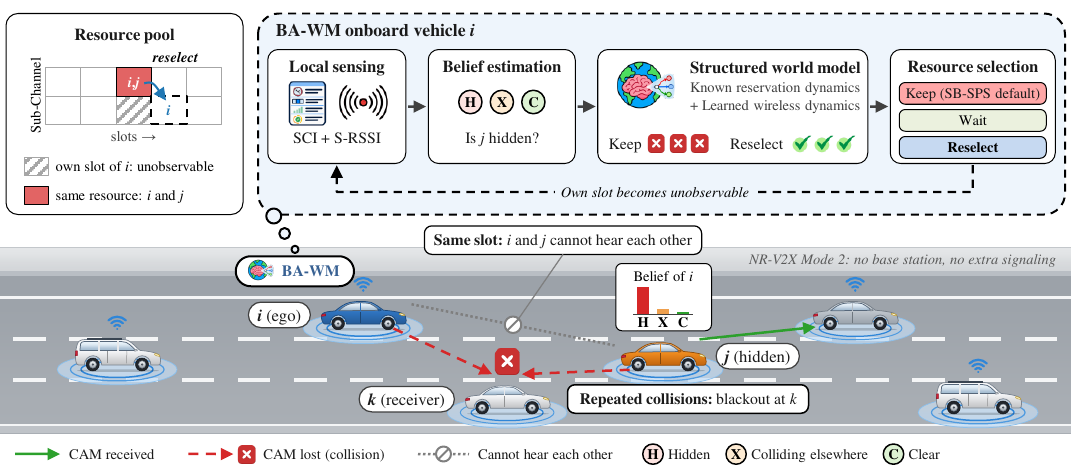}
\caption{Illustration of the considered NR-V2X Mode~2 scenario and the proposed BA-WM framework at vehicle $i$.}
\label{fig:system}
\end{figure*}

\subsection{Network Model}
As shown in Fig.~\ref{fig:system}, we consider an NR-V2X Mode~2 network consisting of a set $\mathcal{V}$ of $N$ vehicles on a multi-lane highway, i.e., $i,j\in\mathcal{V}$. Each vehicle broadcasts one CAM in every reservation period of $T$, which corresponds to a resource reservation interval (RRI) of $T$ and a message frequency of 10~Hz~\cite{garcia2021tutorial}. In each period $t$, the sidelink resource pool consists of $S$ slots and $F$ subchannels, where each resource $r=(s,f)$ occupies one subchannel in one slot, resulting in $R=SF$ resources. We assume that each CAM occupies one resource and consider no blind retransmissions. Let $\rho_i(t)$, $s_i(t)$, and $c_i(t)$ denote the resource, slot, and reselection counter of vehicle $i$ in period $t$, respectively.

\subsection{Sidelink Resource Selection and Reception Model}
In Mode~2, each vehicle announces its reservation for the next period through the SCI that accompanies each CAM, and the neighbors that decode the SCI can identify the reserved resource and measure its reference signal received power (RSRP). Therefore, vehicle $i$ only knows the reservations of the neighbors whose SCIs it has decoded~\cite{garcia2021tutorial,ts38214r16}. Since all vehicles use the same RRI, a resource reserved in period $t-1$ is expected to remain occupied in period $t$, and the candidate set of vehicle $i$ is given by:
\begin{equation}
\begin{aligned}
\mathcal{C}_i(t)&=\bigl\{r:\ s(r)\neq s_i(t-1),\ \mathrm{RSRP}_i^{t-1}(r)<\Gamma_0+3\nu_i\bigr\},\\
\nu_i&=\min\{\nu\in\mathbb{N}:\ |\mathcal{C}_i(t)|\ge \eta R\},
\end{aligned}
\label{eq:cand}
\end{equation}
where $s(r)$ denotes the slot of resource $r$, and $\mathrm{RSRP}_i^{t-1}(r)$ denotes the RSRP of the SCI decoded on $r$ in period $t-1$, which is set to $-\infty$ if no SCI is decoded. The first condition excludes the previous transmission slot of vehicle $i$, which it cannot sense due to half-duplex operation, while the second condition excludes the neighboring reservations whose RSRP is not lower than the threshold. The threshold starts from $\Gamma_0$ and increases until at least a fraction $\eta$ of the $R$ resources remains in the candidate set~\cite{ts38214r16}.

When vehicle $i$ selects a resource, it randomly draws its counter $c_i$ from $\{5,\dots,15\}$ for an RRI of 100~ms and decreases it by one after each transmission. When $c_i$ reaches zero, the vehicle keeps its resource with probability $\Pkeep$ and draws a new counter; otherwise, it randomly selects a new resource from $\mathcal{C}_i(t)$~\cite{ts38214r16,ts38321}. Moreover, the signal-to-interference-plus-noise ratio (SINR)~\cite{11091498} of the CAM from vehicle $i$ to vehicle $j$ is given by:
\begin{equation}
\gamma_{ij}(t)=\frac{P_{ij}(t)}{N_0+\sum_{k\neq i:\ \rho_k(t)=\rho_i(t)}P_{kj}(t)},
\label{eq:sinr}
\end{equation}
where $P_{ij}(t)$ denotes the received power, including path loss and shadowing, and $N_0$ denotes the noise power. Vehicle $j$ decodes the CAM of vehicle $i$ if $\gamma_{ij}(t)\ge\gamma_d$ and $s_j(t)\neq s_i(t)$, where the second condition reflects half-duplex operation. SCI decoding follows the same conditions with a lower threshold $\gamma_c$. Due to these rules, two types of conflicts cannot be detected through sensing. First, two vehicles that reselect in the same period rely on the same sensing information from period $t-1$ and may select the same resource~\cite{11309893,11310573}. Second, two vehicles that transmit in the same slot cannot decode each other's SCIs, even on different subchannels. In both cases, the conflict persists until one vehicle reselects~\cite{11511819}. For example, vehicles $i$ and $j$ in Fig.~\ref{fig:system} transmit on the same resource R2, so neither vehicle can detect the other, while their CAMs repeatedly collide at vehicle $k$.

At the end of period $t$, the local observation $o_i(t)$ of vehicle $i$ includes 1) the decoded SCIs and CAMs with their sender, resource, RSRP, position, and speed, 2) the S-RSSI of each monitored resource, and 3) its own resource and counter. Since vehicle $i$ cannot observe its transmission slot $s_i(t)$, its resource selection also determines which resources it cannot observe. From the viewpoint of vehicle $i$, each tracked neighbor $j$ is \textit{clear}-$C$ if it transmits in a monitored slot without a collision, e.g., vehicle $k$, \textit{colliding elsewhere}-$X$ if it collides with another vehicle in a monitored slot, e.g., vehicles $m$ and $n$ on resource R6, and \textit{hidden}-$H$ if it transmits in the same slot as vehicle $i$. Reselection at vehicle $i$ can resolve state $H$ but does not directly resolve state $X$. However, a missing SCI can result from any of the three states. To distinguish them, we use the residual energy of each monitored resource, i.e., its S-RSSI minus the power of any decoded SCI. A neighbor in state $X$ leaves residual energy in a monitored resource, whereas a neighbor in state $H$ transmits in the unobserved slot.

\subsection{Problem Formulation}
Since the PRR cannot distinguish a long interruption from the same number of scattered packet losses, we weight each packet loss by the length of the current run of consecutive losses. Let $\mathcal{A}(t)$ denote the set of ordered vehicle pairs within the awareness range $d_{\mathrm{aw}}$ in period $t$. For each pair $(i,j)\in\mathcal{A}(t)$, let $f_{ij}(t)=1$ if vehicle $j$ fails to decode the CAM of vehicle $i$ and $f_{ij}(t)=0$ otherwise, and let $L_{ij}(t)=(L_{ij}(t-1)+1)f_{ij}(t)$ denote the current run of consecutive failures. Then, the burst-weighted cost of the network is given by:
\begin{equation}
J(\pi)=\mathbb{E}_{\pi}\Bigl[\sum_{t}\sum_{(i,j)\in\mathcal{A}(t)} f_{ij}(t)\bigl(w+\lambda L_{ij}(t)\bigr)\Bigr],
\label{eq:cost}
\end{equation}
where $w$ and $\lambda$ denote the weights of a missed packet and of the burst penalty, respectively. Under this cost, a run of $n$ consecutive failures costs $nw+\lambda n(n+1)/2$, which grows quadratically with the blackout length. For example, if vehicle $i$ in Fig.~\ref{fig:system} keeps resource R2 while $j$ remains hidden, vehicle $k$ misses five consecutive CAMs of vehicle $i$ (i.e., 500~ms without an update), which costs 12.5 with $w=1$ and $\lambda=0.5$, whereas reselecting resource R4 keeps the run at zero.

At the start of each period, each vehicle decides an action $a_i(t)$, i.e., keeping its current resource $\rho_i(t-1)$ or reselecting a resource in $\mathcal{C}_i(t)$. When the counter expires, the SB-SPS keep-or-reselect rule is applied first, so the proposed framework only adds reselections that the standard procedure would not make. Moreover, each vehicle only uses its local information $\mathcal{I}_i(t)=\{o_i(1{:}t-1),a_i(1{:}t-1)\}$. Therefore, the burst-weighted cost minimization problem can be formulated as follows:
\begin{mini!}|s|[2]<b>
{\pi_1,\dots,\pi_N}{J(\pi)}{\label{P1}}{\textbf{P1:}}
\addConstraint{a_i(t)\in\{\text{keep}\}\cup\mathcal{C}_i(t),~\forall i,t}\label{c:legal}
\addConstraint{a_i(t)\sim\pi^{\mathrm{SPS}}(\cdot\mid c_i(t)),~\text{if}~c_i(t)=0}\label{c:sps}
\addConstraint{a_i(t)\sim\pi_i(\cdot\mid\mathcal{I}_i(t)),~\forall i,t}\label{c:local}
\end{mini!}
where constraint (\ref{c:legal}) ensures that each vehicle only selects legal SB-SPS candidates, constraint (\ref{c:sps}) guarantees that the SB-SPS rule is followed when the counter expires, and constraint (\ref{c:local}) indicates that each vehicle only uses its local information. It can be observed that problem \textbf{P1} is a decentralized partially observable Markov decision process (Dec-POMDP), which is intractable to solve exactly in general~\cite{bernstein2002decpomdp}. To address this problem, we propose BA-WM in the next section.

\section{Proposed Solution}\label{Proposed}

The formulated problem \textbf{P1} is difficult to solve directly for two reasons. First, the states of neighboring vehicles are partially observable, and the action of each vehicle determines which slot it cannot observe. Second, a reservation persists over multiple periods, so the consequence of each decision unfolds over the whole reservation. Therefore, we decompose the decision at each vehicle into three steps, i.e., belief estimation, a structured world model, and world model-based resource selection. BA-WM requires no signaling beyond Release~16 and keeps the SB-SPS decision unless reselection is predicted to reduce the burst-weighted cost by more than a margin $\delta$.

\subsection{Belief Estimation of Neighboring Reservations}\label{SecBelief}
To determine which neighbors may be hidden in its slot, vehicle $i$ tracks every neighbor $j$ that it has decoded within the last $W$ periods and whose distance $\hat d_{ij}$, dead-reckoned from the latest CAM of $j$, is within the tracking range.\footnote{Hereinafter, a neighbor refers to such a tracked vehicle unless otherwise stated.} For each neighbor, vehicle $i$ maintains a belief $b_{ij}(t)=\bigl(b^{C}_{ij}(t),b^{X}_{ij}(t),b^{H}_{ij}(t)\bigr)$, i.e., the probabilities of states $C$, $X$, and $H$ relative to its current slot, which summarizes its local information about the hidden states~\cite{kaelbling1998pomdp}. After each period, the belief is updated by prediction and correction as follows:
\begin{equation}
b^{z}_{ij}(t)\propto p_\theta\bigl(o_{ij}(t)\mid z,a_i(t)\bigr)\textstyle\sum_{z'} p\bigl(z\mid z',a_i(t)\bigr)\,b^{z'}_{ij}(t-1),
\label{eq:belief}
\end{equation}
where $z,z'\in\{C,X,H\}$, $p(z\mid z',a_i(t))$ is the transition model in Section~\ref{SecWM}, which predicts the state after the executed action, and $p_\theta(\cdot)$ is the observation model, which corrects the prediction with the new observation.

The observation $o_{ij}(t)$ of neighbor $j$ takes one of three values: the SCI of $j$ is decoded; it is not decoded, but some residual energy matches $j$; or neither. For this S-RSSI-based energy matching, vehicle $i$ compares the strongest residual energy over the monitored resources, $u_i(t)$, with the power that it expects from $j$, i.e., $\hat P_{ij}(t)=\mathrm{RSRP}_{ij}(\tau)-[\mathrm{PL}(\hat d_{ij}(t))-\mathrm{PL}(d_{ij}(\tau))]$, where $\tau$ is the last period in which $j$ was decoded and $\mathrm{PL}(\cdot)$ is the path loss. In other words, vehicle $i$ corrects the last RSRP of $j$ by the path-loss change caused by the movement of the vehicles. Then, the match flag is $m_{ij}(t)=1$ if $u_i(t)\ge\hat P_{ij}(t)-6$~dB, and $m_{ij}(t)=0$ otherwise.

\begin{table}[t]
\centering
\caption{Observation Model of BA-WM for a Tracked Neighbor}
\label{tab:obs}
\renewcommand{\arraystretch}{1.1}
\setlength{\tabcolsep}{3pt}
\begin{tabular}{|c|c|c|c|}
\hline
\textbf{Observation} & \textbf{$C$ (clear)} & \textbf{$X$ (elsewhere)} & \textbf{$H$ (hidden)} \\ \hline \hline
Decoded & $p_{\mathrm{rx}}$ & $\epsilon$ & $0$ \\ \hline
Silent, matched & $(1-p_{\mathrm{rx}})q_m$ & $(1-\epsilon)q_x$ & $p_{\mathrm{sp}}$ \\ \hline
Silent, no match & $(1-p_{\mathrm{rx}})(1-q_m)$ & $(1-\epsilon)(1-q_x)$ & $1-p_{\mathrm{sp}}$ \\ \hline
\end{tabular}
\end{table}

The resulting observation model is summarized in Table~\ref{tab:obs}, where the $H$ column depends on the action of vehicle $i$. Specifically, a hidden neighbor cannot be decoded, since vehicle $i$ transmits in the same slot, and its match probability $p_{\mathrm{sp}}$ is low, since it leaves no energy in the monitored slots. In contrast, a conventional observation model that does not depend on the action sets the $H$ column equal to the $C$ column, so a silent neighbor provides no evidence of a hidden reservation. Hence, a missing SCI alone does not indicate a hidden neighbor, and the residual energy helps distinguish state $H$ from state $X$. The probabilities $p_{\mathrm{rx}}(\hat d,n_{\mathrm{vis}})$, $q_m$, $q_x$, and $p_{\mathrm{sp}}(\hat P,n_{\mathrm{res}})$ are logistic functions of the distance or expected power and of the local load, i.e., the numbers of decoded neighbors $n_{\mathrm{vis}}$ and resources with residual energy $n_{\mathrm{res}}$.

\subsection{Structured World Model}\label{SecWM}
Then, BA-WM predicts how the state of each neighbor evolves from one period to the next. The world model separates the reservation dynamics, which are known from the SB-SPS rules, from the wireless dynamics, which depend on vehicles that vehicle $i$ cannot observe, so it does not need to learn the known protocol behavior from data.

\subsubsection{Known Reservation Dynamics}
For periodic CAMs of fixed size, resource reselection is determined by the reselection counter, and the number of consecutive transmissions $D$ on the same resource can be expressed as follows:
\begin{equation}
\begin{aligned}
D&=\textstyle\sum_{m=1}^{M}\mathrm{RC}_m,\quad \mathrm{RC}_m\sim\mathcal{U}\{5,\dots,15\},\\
\Pr(M=m)&=(1-\Pkeep)\,\Pkeep^{\,m-1},\quad m\ge 1,
\end{aligned}
\label{eq:D}
\end{equation}
where $\mathrm{RC}_m$ denotes the $m$-th counter drawn on the same resource, and $M$ denotes the number of counters drawn before reselection. Accordingly, the survival and hazard functions of a reservation are given by:
\begin{equation}
G(n)=\Pr(D\ge n),\qquad h(\alpha)=1-\frac{G(\alpha+1)}{G(\alpha)},
\label{eq:hazard}
\end{equation}
where $G(n)$ denotes the probability that a reservation lasts for at least $n$ transmissions, and $h(\alpha)$ denotes the probability that it ends after its $\alpha$-th transmission, given that it has lasted until then. Since these probabilities depend only on the counter range and $\Pkeep$, BA-WM calculates them directly instead of learning them. Similarly, the resource of vehicle $i$ survives $l$ more periods with probability $Q_i(l)$, where $Q_i(l)=1$ for $l\le c_i(t)$ and $Q_i(l)=\Pkeep G(l-c_i(t))$ otherwise. When vehicle $i$ keeps its resource, the predicted belief can be expressed as:
\begin{equation}
\begin{aligned}
\tilde b^{H}&=b^{H}\bigl(1-h(\alpha^{H})\bigr)+\bigl(b^{C}+b^{X}\bigr)h(\alpha^{V})\beta_0,\\
\tilde b^{X}&=b^{X}\kappa(k)+b^{C}\bigl(1-h(\alpha^{V})\bigr)\xi\\
&\quad+\bigl(b^{C}+b^{X}\bigr)h(\alpha^{V})(1-\beta_0)\xi,
\end{aligned}
\label{eq:trans}
\end{equation}
where we drop the subscript $ij$ for brevity, $\tilde b^{C}=1-\tilde b^{H}-\tilde b^{X}$, $k$ is the number of periods during which $j$ has been silent, $\alpha^{V}$ is the age of the last known reservation of $j$, and $\alpha^{H}$ is the age of the reservation that $j$ would hold in the slot of vehicle $i$ (equal to $k$ if $j$ moved there after it became silent). The first line indicates that a hidden neighbor remains hidden until its reservation ends, and a visible neighbor whose reservation ends moves to the slot of vehicle $i$ with probability $\beta_0$. The second line indicates that a collision elsewhere persists with probability $\kappa(k)$, and a visible neighbor starts colliding elsewhere with probability $\xi$. If vehicle $i$ reselects, its action changes what it can observe, so the belief mass in $H$ moves to the monitored slots, and a neighbor last seen in the new slot of vehicle $i$ moves to $H$ with probability $1-h(\alpha^{V})$.

\subsubsection{Learned Wireless Dynamics}
The remaining probabilities depend on vehicles that vehicle $i$ does not observe. $\beta_0$ and $\beta_1$ are the probabilities that a reselecting neighbor moves to the slot of vehicle $i$ when the reservation of vehicle $i$ is already announced and when both vehicles reselect in the same period, respectively. The collision rate $\xi$ and the persistence $\kappa(k)$ depend on a third vehicle. Moreover, $\psi_0$ and $\psi_1$ are the probabilities that a neighbor in the slot of vehicle $i$ also shares its subchannel, and $q_c(d_{iv},d_{jv})$ is the probability that receiver $v$ still decodes the CAM of vehicle $i$ when vehicle $j$ uses the same resource. Among them, $\kappa$ is the most important, since a neighbor often becomes silent when its old reservation expires and its new reservation collides elsewhere. By learning $\kappa$ as a function of the silence length $k$, BA-WM avoids mistaking such persistent collisions for hidden reservations.

\subsection{World Model-Based Resource Selection}\label{SecSelection}
Next, BA-WM uses the belief and the world model to predict the future belief states over a horizon of $K$ periods and the costs of three options, i.e., keeping the resource, reselecting a new resource, and waiting for further observations.

\subsubsection{Keeping the Resource}
A hidden conflict with neighbor $j$ continues in a future period only if the reservations of both $j$ and vehicle $i$ are still active. Moreover, each such period costs more than the previous one, since the run of failures keeps growing. Therefore, the predicted cost of keeping the resource can be calculated as:
\begin{equation}
\begin{aligned}
\Ekeep_i&=\sum_j b^{H}_{ij}\bigl(2+\psi_{ij}\mu_{ij}\bigr)\sum_{l=1}^{K}\frac{G(\alpha^{H}_{ij}+l)}{G(\alpha^{H}_{ij})}\,Q_i(l)\\
&\qquad\times\bigl(w+\lambda(k_{ij}+l)\bigr),\\
\mu_{ij}&=\textstyle\sum_v\bigl(1-q_c(\hat d_{iv},\hat d_{jv})\bigr),
\end{aligned}
\label{eq:keep}
\end{equation}
where the ratio $G(\alpha^{H}_{ij}+l)/G(\alpha^{H}_{ij})$ is the probability that the reservation of $j$ survives $l$ more periods, the factor 2 counts the two directions of the link between $i$ and $j$, and $\mu_{ij}$ is the expected number of the other receivers of vehicle $i$ that are lost if $j$ also shares its subchannel, which happens with probability $\psi_{ij}\in\{\psi_0,\psi_1\}$.

\subsubsection{Reselecting a Resource}
BA-WM ranks every candidate $r\in\mathcal{C}_i(t)$ by the predicted cost of its slot and subchannel, i.e., risk-aware ranking. Each visible neighbor within $d_{\mathrm{aw}}$ that transmits in slot $s(r)$ adds $2\Phi(\alpha)$, where $\Phi(\alpha)=\sum_{l=1}^{K}[G(\alpha+l)/G(\alpha)]\,G(l)(w+\lambda l)$ is the expected burst-weighted overlap between the remaining reservation of that neighbor and a new reservation of vehicle $i$. In addition, each farther neighbor that reserves $r$ itself adds $\Phi(\alpha)$ times its expected receiver losses. Then, BA-WM keeps the lowest-cost candidates until they cover 20\% of the pool, including ties, and randomly selects one of them, since a deterministic choice would send the vehicles that reselect in the same period to the same resource. Accordingly, the predicted cost $\Eres_i$ is the mean cost of this shortlist plus the risk that a neighbor reselecting in the same period moves to the new slot, which is obtained from the hazards of the visible neighbors and $\beta_1$.

\subsubsection{Waiting for Further Observations}
Waiting is not a separate transmission action. Instead, vehicle $i$ keeps its resource for one more period to collect another observation and then reconsiders its decision with a sharper belief. The predicted cost of waiting can be given as:
\begin{equation}
\Ewait_i=b^{H}_{ij^\ast}e^{(1)}_{ij^\ast}+\sum_{o}\Pr(o)\min\bigl\{\Ekeep_i\bigl(b'(o)\bigr),\Eres_i\bigr\},
\label{eq:wait}
\end{equation}
where $j^\ast$ is the neighbor with the largest contribution to $\Ekeep_i$, $e^{(1)}_{ij^\ast}$ is its one-period cost, and $b'(o)$ is the posterior belief after observation $o$. Finally, BA-WM reselects only if $\Eres_i+\delta<\min(\Ekeep_i,\Ewait_i)$. When one more observation is likely to resolve an uncertain belief, $\Ewait_i$ is small, and thus BA-WM waits instead of reselecting. The procedure of BA-WM is summarized in Algorithm~\ref{alg:bawm}.

\begin{algorithm}[t]
\caption{Decision Procedure of BA-WM at Vehicle $i$}\label{alg:bawm}
\textbf{Input:} $b_i(t-1)$, CAMs, learned components, $G$, $h$, $\delta$, and $K$.
\begin{algorithmic}[1]
    \State Update $\hat d_{ij}$ of the tracked neighbors from their CAMs.
    \State Compute $\Ekeep_i$ by (\ref{eq:keep}) over all $j$ with $b^H_{ij}>0.02$.
    \If{$c_i(t)=0$}
        \State Apply the SB-SPS keep-or-reselect rule with $\Pkeep$.
    \ElsIf{$\Ekeep_i>\delta$}
        \State Rank $\mathcal{C}_i(t)$; compute $\Eres_i$, $\Ewait_i$ by (\ref{eq:wait}).
        \State Reselect if $\Eres_i+\delta<\min(\Ekeep_i,\Ewait_i)$, else keep.
    \EndIf
    \State Transmit on $\rho_i(t)$; collect the SCIs, CAMs, and S-RSSI.
    \State Update the belief by (\ref{eq:trans}), (\ref{eq:belief}), and Table~\ref{tab:obs}.
\end{algorithmic}
\textbf{Output:} Action $a_i(t)$ and updated belief $b_i(t)$.
\end{algorithm}

\subsection{Model Training and Computational Complexity}\label{SecLearning}
We fit the learned components offline on the logs of SB-SPS simulations, in which every vehicle also reselects at random with probability 0.02 per period, so that the logs contain the reselection action and simultaneous reselections. The simulator labels each tracked pair with its true state in $\{C,X,H\}$, but these labels are only used for training, whereas BA-WM only uses local information during operation. Each learned component is a weighted logistic regression on four to six features fitted by Newton's method, except $\kappa$, which is a smoothed table over the silence length. In each period, the belief update at each vehicle requires $\mathcal{O}(n)$ operations, where $n$ is the number of tracked neighbors, and the keep cost requires $\mathcal{O}(n_h(K+n))$ operations, where $n_h$ is the number of neighbors with $b^H_{ij}>0.02$, which is typically much smaller than $n$. The candidate ranking and the waiting option require $\mathcal{O}(R+n^2)$ operations in the worst case, but only the few vehicles whose keep cost exceeds $\delta$ execute them. Therefore, the typical computational cost of BA-WM is dominated by the belief update, which grows linearly with $n$.

\section{Performance Evaluation}\label{Performance}

In this section, we evaluate the proposed BA-WM through system-level simulations. First, we describe the simulation settings and the training configuration. Then, we introduce the benchmark schemes and the performance metrics, and finally, we analyze the simulation results.

\subsection{Simulation Settings and Training Configuration}
In this paper, we consider a 2-km wrap-around highway with three lanes in each direction, where each vehicle broadcasts 10-Hz CAMs using the Mode~2 procedure. To evaluate BA-WM under different network loads, we vary the vehicle density from 100 to 300~vehicles/km, i.e., from 200 to 600 vehicles that share one resource pool. We adopt the WINNER+ B1 line-of-sight path loss model that 3GPP TR~36.885 specifies for highways~\cite{tr36885}. Our Python simulator models periodic CAMs, the SB-SPS procedure, SINR-threshold decoding, and half-duplex reception, without blind retransmissions or in-band emission. Therefore, it captures the main behavior of SB-SPS rather than the complete 3GPP procedure implemented in WiLabV2Xsim~\cite{todisco2021wilab} or the ns-3 5G-LENA module~\cite{ali2021nrv2x}. The detailed simulation parameters are provided in Table~\ref{tab:params}.

We train the learned components of BA-WM and the DQN benchmark and select all tunable parameters at 150~vehicles/km on validation runs that are not used for testing, and we evaluate them at the other densities without retraining. For BA-WM, we set the prediction horizon and the decision margin to $K=15$ periods, i.e., the longest reservation at $\Pkeep=0$, and $\delta=8$, respectively, based on the validation results. Unless otherwise stated, the results are averaged over five independent simulation runs, each of which consists of 400 reservation periods (40~s) after a warm-up of 50 periods, and all schemes are evaluated in the same simulation scenarios.

\begin{table}[t]
\centering
\setlength{\arrayrulewidth}{0.12mm}
\setlength{\tabcolsep}{3pt}
\renewcommand{\arraystretch}{1.05}
\caption{Simulation Parameters}
\label{tab:params}
\begin{tabular}{|l|c|}
\hline
\textbf{Parameter} & \textbf{Value} \\ \hline \hline
Highway (wrap-around) & 2~km, 3 lanes per direction \\ \hline
Vehicle density (training) & 100-300 (150)~veh/km \\ \hline
Vehicle speed & $\mathcal{N}(100, 10^2)$~km/h \\ \hline
Carrier frequency, subcarrier spacing & 5.9~GHz, 15~kHz \\ \hline
Resource pool per period, $S\times F$ & $100$ slots $\times$ $2$ subchannels \\ \hline
Transmit power, noise figure & 23~dBm, 9~dB \\ \hline
Path loss, shadowing (std., decorr.) & WINNER+ B1 LOS, 3~dB, 25~m \\ \hline
Data, SCI decoding thresholds $\gamma_d$, $\gamma_c$ & 3~dB, 0~dB \\ \hline
RRI $T$, reselection counter $\mathrm{RC}$ & 100~ms, $\mathcal{U}\{5,\dots,15\}$ \\ \hline
Keep probability $\Pkeep$ & 0; and 0.4, 0.8 in Sec.~\ref{SecHorizon} \\ \hline
RSRP threshold $\Gamma_0$, candidate ratio $\eta$ & -$110$~dBm, 20\% \\ \hline
Awareness range $d_{\mathrm{aw}}$ & 150~m \\ \hline
Cost weights $w$, $\lambda$ & 1, 0.5 \\ \hline
Prediction horizon $K$, margin $\delta$ & 15 periods, 8 \\ \hline
Tracking window $W$, tracking range & 20 periods, 400~m \\ \hline
\end{tabular}
\end{table}

\subsection{Benchmarks for Performance Comparison}\label{SecBench}
To evaluate the effectiveness of the proposed framework, we compare it with the following benchmark schemes:
\begin{itemize}
    \item \textbf{SB-SPS:} The conventional Release~16 procedure.
    \item \textbf{HD-aware SPS:} SB-SPS that also excludes the slots of the neighbors decoded within $d_{\mathrm{hd}}$ in the last period, as long as 20\% of the pool remains, i.e., it avoids the visible slots of neighbors.
    \item \textbf{Silence Rule:} A vehicle reselects once when a neighbor within $d_{\mathrm{r}}$ has been silent for $k_s$ periods, i.e., it relies on missing messages alone.
    \item \textbf{Silence + S-RSSI Rule:} The silence rule, whose trigger is suppressed when the residual energy matches the silent neighbor. It uses the same observations as BA-WM but without the world model.
    \item \textbf{DQN:} A double DQN~\cite{mnih2015dqn,vanhasselt2016ddqn} shared by all vehicles, which represents model-free RL. Its 15 features include the counter and reservation age of the vehicle, its number of nearby neighbors, and the silence length, distance, S-RSSI match, and reselection timing of its three longest-silent nearby neighbors, and its reward is the negative burst-weighted cost of its links.
\end{itemize}
The DQN has two hidden layers of 64 units and is trained with 16 parallel simulators for about 16 million decisions, where the checkpoint with the lowest validation cost is obtained after 9.6 million decisions. With the same validation procedure, we set $d_{\mathrm{r}}=200$~m for both silence rules with $k_s=2$ and $k_s=1$, respectively, and $d_{\mathrm{hd}}=100$~m for HD-aware SPS. The rule-based schemes and the DQN select candidates with the half-duplex exclusion of HD-aware SPS at $d_{\mathrm{hd}}=200$~m.

\subsection{Performance Metrics}
We adopt four metrics to evaluate the reliability of CAM delivery. First, the PRR is the fraction of CAMs decoded by the vehicles within $d_{\mathrm{aw}}$. Second, the blackout fraction is the proportion of link-periods in which the current run of failures is at least 5, i.e., no update for 500~ms or more, and we also report it for 10 failures (1~s). Third, the burst-weighted cost in (\ref{eq:cost}) is reported per link-period. Finally, the reselection rate is the number of reselections per vehicle per second. The blackout fraction and the burst-weighted cost are the primary metrics, while the PRR and the reselection rate show whether a scheme reduces long blackouts at the expense of reliability.

\subsection{Results Analysis}

\subsubsection{Impact of Vehicle Density}
\begin{figure}[t]
\centering
\includegraphics[width=\columnwidth]{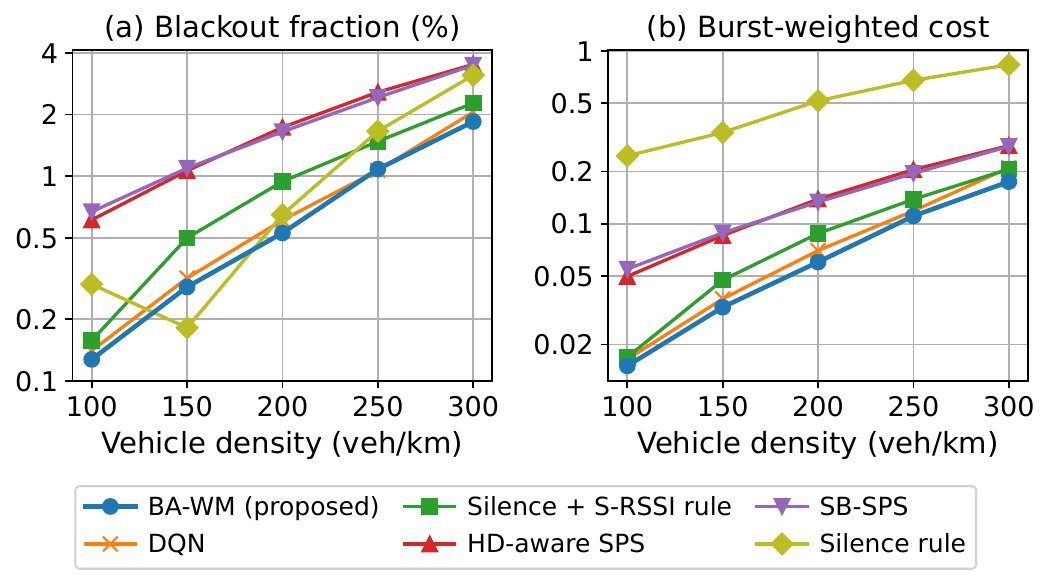}
\caption{Performance comparison under different vehicle densities: (a) blackout fraction and (b) burst-weighted cost.}
\label{fig:density}
\end{figure}

In Fig.~\ref{fig:density}, we compare the communication performance of BA-WM and the benchmark schemes under different vehicle densities. As the density increases, more vehicles compete for the same resource pool, so the blackout fraction and the burst-weighted cost of all schemes increase. As shown in Fig.~\ref{fig:density}(a), BA-WM reduces the blackout fraction of SB-SPS by 81\%, 74\%, 68\%, 55\%, and 47\% from 100 to 300~vehicles/km, respectively. Moreover, BA-WM achieves the lowest burst-weighted cost at every density in Fig.~\ref{fig:density}(b), which is 37\%-72\% lower than that of SB-SPS and 7\%-15\% lower than that of the strongest benchmark. This improvement is attributed to the ability of BA-WM to estimate hidden reservations and reselect resources before the failures continue over multiple periods. The improvement also holds at the untrained densities, since the SB-SPS-based dynamics do not depend on the density and the learned components only describe local probabilities. It is worth noticing that, at 250~vehicles/km, the DQN achieves a slightly lower blackout fraction than BA-WM, 1.07\% against 1.08\% for 500~ms and 0.129\% against 0.141\% for 1~s. Although BA-WM still achieves a lower burst-weighted cost and a higher PRR.

\begin{table}[t]
\centering
\caption{Performance Comparison at the Training Density 150~veh/km and an Unseen Density 250~veh/km.}
\label{tab:main}
\renewcommand{\arraystretch}{1.05}
\setlength{\tabcolsep}{3.5pt}
\begin{tabular}{|l|c|c|c|c|c|c|}
\hline
 & \multicolumn{3}{c|}{\textbf{150 veh/km}} & \multicolumn{3}{c|}{\textbf{250 veh/km}} \\ \hline
\textbf{Scheme} & \textbf{PRR} & \textbf{Cost} & \textbf{Resel.} & \textbf{PRR} & \textbf{Cost} & \textbf{Resel.} \\ \hline
SB-SPS & 97.13 & 0.0885 & 1.00 & 93.80 & 0.1955 & 1.00 \\ \hline
HD-aware SPS & 97.27 & 0.0854 & 1.00 & 93.56 & 0.2053 & 1.00 \\ \hline
Silence rule & 80.26 & 0.3369 & 8.58 & 64.54 & 0.6749 & 10.00 \\ \hline
Silence + S-RSSI & 98.27 & 0.0472 & 1.08 & 94.99 & 0.1384 & 1.33 \\ \hline
DQN & 98.50 & 0.0368 & 1.12 & 95.36 & 0.1187 & 1.33 \\ \hline
BA-WM & \textbf{98.66} & \textbf{0.0329} & 1.10 & \textbf{95.80} & \textbf{0.1108} & 1.17 \\ \hline
\end{tabular}
\end{table}

Table~\ref{tab:main} further compares all schemes at the training density and an unseen density. The silence rule achieves the lowest 1-s blackout fraction at both densities 0.001\% and 0.071\% by reselecting frequently, i.e., in 86\% of vehicle-periods at 150~vehicles/km. However, since most silences 76\% are not caused by a hidden neighbor, these excessive reselections create new collisions and reduce its PRR to 80.26\% and 64.54\%, respectively, so its burst-weighted cost is 10 and 6 times that of BA-WM. The silence + S-RSSI rule avoids most of these reselections, but it ignores how long the hidden reservations will continue, and BA-WM further reduces its cost by 30\% at 150~vehicles/km. The DQN receives the same observations and reselects about as often as BA-WM, 1.12 against 1.10 reselections per second, but its cost is 12\% higher, since it has no model that combines these observations with the silence lengths and reservation ages over time. Finally, BA-WM achieves the highest PRR at both densities, 98.66\% and 95.80\%, with only 10\% and 17\% more reselections than SB-SPS.

\subsubsection{Effectiveness of Hidden Conflict Mitigation}
\begin{figure}[t]
\centering
\includegraphics[width=\columnwidth]{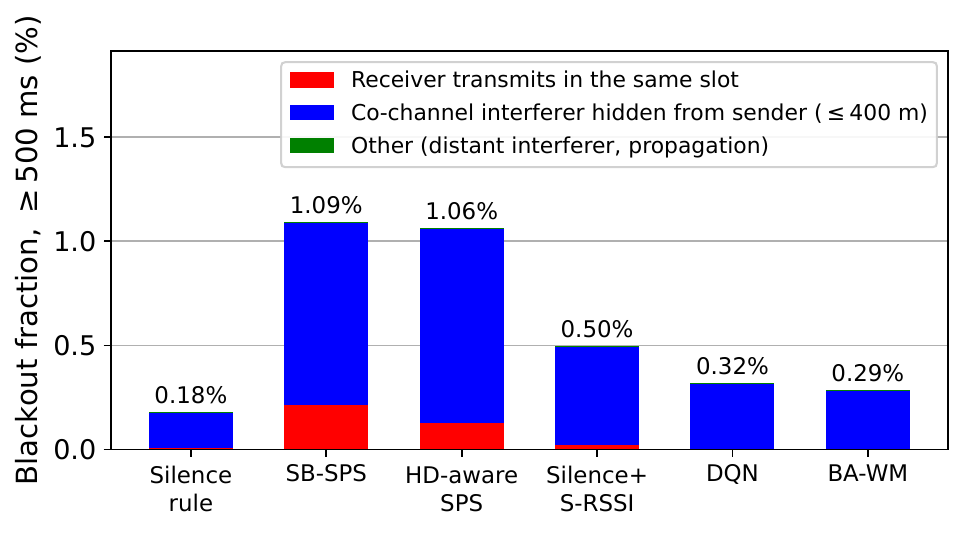}
\caption{Causes of the communication blackouts at 150~vehicles/km.}
\label{fig:cause}
\end{figure}

To further investigate the effectiveness of BA-WM, we analyze the causes of communication blackouts at 150~vehicles/km in Fig.~\ref{fig:cause}. In the considered scenario without in-band emission, a CAM can only collide with the CAM of a vehicle that uses the same resource, i.e., a vehicle that transmits in the slot of the sender, which the sender itself cannot decode. As a result, 99.8\% of the blackout time under SB-SPS comes from conflicts hidden from the sender. Specifically, about 20\% is caused by receivers that transmit in the same slot as the sender, and about 80\% by co-channel interferers within 400~m of the sender, which are exactly the states that BA-WM considers within its tracking range. By estimating these hidden reservations, BA-WM reduces the half-duplex part from 0.214\% to 0.005\% of the link-time (98\% lower) and the hidden-interferer part from 0.877\% to 0.281\% (68\% lower). In contrast, HD-aware SPS reduces the half-duplex part by avoiding the slots of its decoded neighbors, but it increases the hidden-interferer part from 0.877\% to 0.931\%. Therefore, avoiding the visible slots without considering the hidden ones mostly shifts the conflicts.

\begin{table}[t]
\centering
\caption{Ablation Study of BA-WM, ``Pro.'' Denotes the Share of Vehicle-Periods With a Proactive Reselection}
\label{tab:abl}
\renewcommand{\arraystretch}{1.05}
\setlength{\tabcolsep}{4pt}
\begin{tabular}{|l|c|c|c|c|}
\hline
 & \multicolumn{2}{c|}{\textbf{150 veh/km}} & \multicolumn{2}{c|}{\textbf{250 veh/km}} \\ \hline
\textbf{Variant} & \textbf{Cost} & \textbf{Pro. (\%)} & \textbf{Cost} & \textbf{Pro. (\%)} \\ \hline
BA-WM (full) & 0.0329 & 1.22 & 0.1108 & 2.00 \\ \hline
w/o action-dependent obs. & 0.0898 & 0.00 & 0.2278 & 0.00 \\ \hline
w/o S-RSSI matching & 0.0428 & 2.02 & 0.1368 & 2.36 \\ \hline
w/o SB-SPS-based dynamics & 0.0330 & 1.08 & 0.1088 & 2.61 \\ \hline
Myopic prediction ($K=1$) & 0.0312 & 1.41 & 0.1075 & 2.83 \\ \hline
w/o waiting option & 0.0419 & 3.49 & 0.1356 & 5.65 \\ \hline
w/o risk-aware ranking & 0.0371 & 1.77 & 0.1074 & 2.47 \\ \hline
\end{tabular}

\end{table}

\subsubsection{Contribution of the Proposed Components}
In Table~\ref{tab:abl}, we evaluate the contribution of each component by removing one component at a time, where the myopic variant ($K=1$) uses its own validated margin, which is also $\delta=8$. Overall, the action-dependent observation model contributes the largest improvement. Without it, BA-WM cannot detect hidden reservations and makes no proactive reselections, so its cost increases by 173\% at 150~vehicles/km and by 106\% at 250~vehicles/km, i.e., to the level of SB-SPS or higher, since the candidate ranking alone cannot move a vehicle away from an undetected conflict. Moreover, removing the S-RSSI matching increases the cost by 30\% and 23\%, since the vehicle then confuses hidden neighbors with neighbors colliding in other slots. The waiting option prevents unnecessary reselections. Without it, the share of vehicle-periods with a proactive reselection increases from 1.22\% to 3.49\% at 150~vehicles/km, and the cost increases by 27\%. In addition, the risk-aware ranking reduces the cost by 13\% at 150~vehicles/km but not at 250~vehicles/km.

On the other hand, the model without SB-SPS-based dynamics, which replaces the hazard function with a constant ending probability of the same mean, and the myopic model achieve costs comparable to the full BA-WM, where the myopic model is 3\%--5\% lower. This is because, under $\Pkeep=0$, a sufficiently large margin already filters out most unnecessary reselections, as discussed in Section~\ref{SecHorizon}. Nevertheless, the SB-SPS-based dynamics considerably improve the multi-period prediction. On an SB-SPS trajectory at 150~vehicles/km, the Brier score, i.e., the mean squared error between the predicted probability that a hidden conflict persists five periods ahead and its outcome, is 0.090 with these dynamics, compared with 0.203 without them. The reason is that a model without reservation-duration information treats a reservation that has served 14 transmissions like one that has served 2, whereas at $\Pkeep=0$, the former ends within one more period and the latter lasts at least three more periods.

\subsubsection{Impact of Reservation Duration and Prediction Horizon}\label{SecHorizon}
\begin{figure}[t]
\centering
\includegraphics[width=\columnwidth]{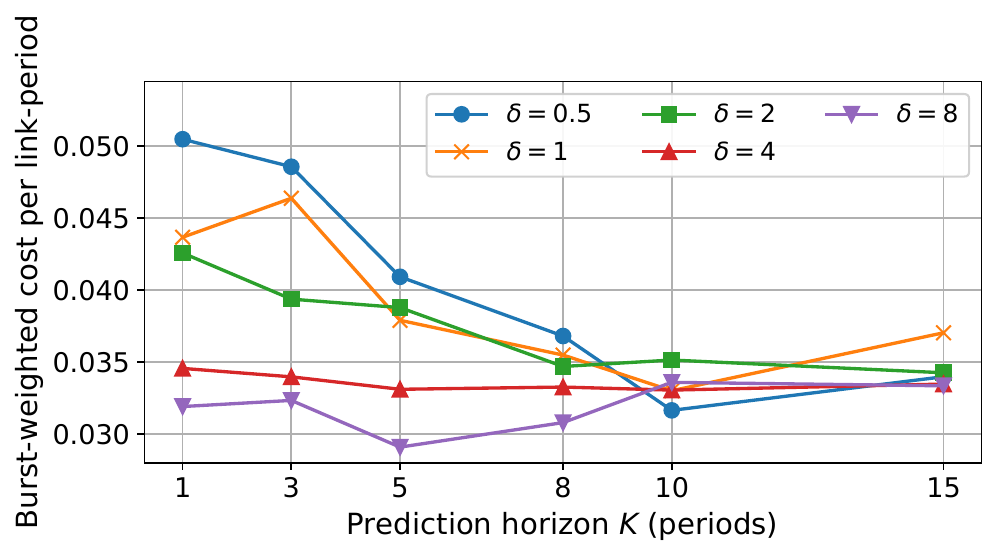}
\caption{Burst-weighted cost of BA-WM versus the prediction horizon $K$ under different decision margins $\delta$ at 150~veh/km.}
\label{fig:horizon}

\end{figure}

Fig.~\ref{fig:horizon} shows the burst-weighted cost of BA-WM at 150~vehicles/km versus the prediction horizon $K$ under different margins $\delta$, averaged over three runs of 300 periods. When the margin is small, a longer horizon considerably reduces the cost. For instance, with $\delta=0.5$, increasing $K$ from 1 to 10 periods reduces the cost from 0.0505 to 0.0316 and the proactive reselections from 6.38\% to 2.43\% of vehicle-periods. This is because a hidden conflict may end by itself within a few periods. Since a myopic prediction only considers the next period, the vehicle unnecessarily reselects to avoid a short-term packet loss, whereas a longer horizon accounts for the remaining reservations of both vehicles, which the SB-SPS-based dynamics predict. As the margin increases, the margin itself filters out these reselections, and the cost varies much less with the horizon. Therefore, a long horizon makes BA-WM less sensitive to the choice of $\delta$. For $\delta$ from 0.5 to 8, the cost varies from 0.0316 to 0.0351 at $K=10$ and from 0.0333 to 0.0370 at $K=15$, whereas it varies from 0.0319 to 0.0505 at $K=1$.

Next, we evaluate the impact of the keep probability at 150~vehicles/km over three runs of 300 periods. Increasing $\Pkeep$ extends the mean reservation from 10 periods at $\Pkeep=0$ to 17 and 50 periods at $\Pkeep=0.4$ and 0.8, respectively, so hidden conflicts can continue for longer periods. Since BA-WM incorporates the SB-SPS reservation dynamics, we only update $\Pkeep$ in its protocol tables without retraining its learned components. At $\Pkeep=0.4$, BA-WM achieves the lowest cost of 0.0221, compared with 0.0268 for the DQN, 0.0341 for the silence + S-RSSI rule, and 0.0708 for SB-SPS, whereas BA-WM with unchanged protocol parameters achieves 0.0332. At $\Pkeep=0.8$, the updated protocol tables reduce the cost of BA-WM from 0.1667 to 0.1060, which is 41\% and 16\% lower than that of SB-SPS (0.1802) and the silence + S-RSSI rule (0.1265), respectively. However, the DQN achieves a slightly lower cost of 0.0973 in this case, since the performance of BA-WM is limited by its neighbor tracking. Specifically, 45\% of the time that nearby vehicles spend in a hidden conflict involves a partner that the observer has never decoded, since the two vehicles enter each other's range while already sharing a slot, and another 44\% involves partners silent for longer than the 20-period tracking window. BA-WM cannot detect these conflicts with untracked partners, whereas the DQN reselects more often (0.88\% against 0.38\% of vehicle-periods), which also breaks them.

\section{Conclusion}\label{Conclusion}
In this paper, we investigated persistent communication failures caused by half-duplex operation in NR-V2X Mode~2. To address this problem, we proposed a belief-aware world model that estimates hidden neighbor reservations from local observations and predicts their future states by incorporating the SB-SPS rules. Specifically, the action-dependent observation model and the S-RSSI-based energy matching allow each vehicle to distinguish hidden neighbors from those colliding in other slots. Meanwhile, the structured world model only learns the wireless dynamics that cannot be derived from the SB-SPS rules. Based on the predicted communication performance, each vehicle determines whether to keep or reselect its resource. Simulation results demonstrated that our proposal reduces communication blackouts by 47\%-81\% compared with conventional SB-SPS and achieves the lowest burst-weighted cost across the evaluated vehicle densities under the default keep probability. Moreover, our proposal adapts to different keep probabilities by only updating its protocol tables without retraining its learned components. In future work, we will investigate the estimation of previously unobserved neighbors and extend the proposed framework to in-band emission, blind retransmissions, and aperiodic traffic.

\bibliographystyle{IEEEtran}
\bibliography{references}

\end{document}